\documentclass[12pt]{article}
\usepackage{graphicx,xcolor,amsmath,amssymb,bm,booktabs}
\usepackage[]{hyperref}
\hypersetup{colorlinks,bookmarks,unicode,linktocpage=true,linkcolor=blue,anchorcolor=blue,citecolor=blue,urlcolor=blue}
\begin{document}
\thispagestyle{empty}
\vspace*{15mm}
\begin{center}
{\Large\bf The CP Phase of a Radiative Higgs Portal \\ for SU(2) Vector Dark Matter}
\vspace{7mm}

\baselineskip 18pt
{\bf Kimiko Yamashita}
\vspace{2mm}

{\it
Department of Physics, Ibaraki University, Mito 310-8512, Japan
\newline
kimiko.yamashita.nd93@vc.ibaraki.ac.jp}\\
\vspace{10mm}
\end{center}
\begin{abstract}
\noindent
We study vector dark matter consisting of the three degenerate gauge bosons $V=(V^\pm,V^0)$ of a spontaneously broken SU(2)$_D$ gauge symmetry.
Loops of dark leptons with complex Yukawa couplings connect $V$ to the Higgs boson, and a single CP phase $\theta$ controls the relative size of the operators $|H|^2V^a_{\mu\nu}V^{a\mu\nu}$ and $|H|^2V^a_{\mu\nu}\tilde V^{a\mu\nu}$.
We focus on the region near the Higgs resonance, where a small coupling is sufficient for the observed relic abundance, so that the limits from direct detection for small $\theta$ and from the electron electric dipole moment (EDM) for large $\theta$ can be satisfied.
There the relic abundance almost fixes the branching ratio of $h\to VV$, and the LHC limit requires $m_V\gtrsim58.2$~GeV.
The CP phase also gives the lightest dark lepton an EDM, and its scattering on nuclei through photon exchange would exclude large CP phases if it were stable, even though it makes up less than $0.1\%$ of the dark matter in our benchmarks.
A tiny Yukawa coupling to the Standard Model leptons lets it decay, while $V$ remains stable on cosmological time scales.
For our benchmark couplings, future direct detection experiments, an electron EDM measurement at the level of $10^{-31}\,e$~cm, and searches for $h\to VV$ at the High-Luminosity LHC and a Higgs factory together cover more than 80\% of the allowed plane of $m_V$ and $\theta$.
For these couplings the electroweak vacuum becomes unstable, which calls for new physics at or below several tens of TeV.
\end{abstract}
\newpage
\setcounter{page}{1}

\baselineskip 18pt
\def\thefootnote{\fnsymbol{footnote}}
\setcounter{footnote}{0}

%%%%%%%%%%%%%%%%%%%%%%%%%%%%%%
\section{Introduction}\label{sec:introduction}

The Higgs portal is one of the simplest connections between dark matter (DM) and the Standard Model (SM)~\cite{Arcadi:2019lka}.
For vector DM $V_\mu$ the portal is usually taken to be $|H|^2V_\mu V^\mu$~\cite{Lebedev:2011iq,Djouadi:2011aa}. The same coupling sets the thermal relic abundance and the spin-independent scattering on nuclei, and direct detection now excludes most of the parameter space, except near the Higgs resonance $m_V\simeq m_h/2$~\cite{Shaikh:2026uv,Arcadi:2026kin}.

For an Abelian dark gauge group, kinetic mixing with the hypercharge gauge boson can be forbidden by a dark parity under which the dark gauge boson is odd. The leading interactions with the SM then arise from dimension-six operators such as $|H|^2V_{\mu\nu}V^{\mu\nu}$ and $|H|^2V_{\mu\nu}\tilde V^{\mu\nu}$~\cite{Yamashita:2024krp,DeFelice:2025qva,Yamashita:2026pmz,Yamashita:2026ump}.
For SU(2)$_D$, renormalizable kinetic mixing is forbidden by gauge invariance without an additional parity.

The CP-odd operator $|H|^2V_{\mu\nu}\tilde V^{\mu\nu}$ avoids the strong limits from direct detection.
Its contribution to scattering on nuclei vanishes in the limit of zero momentum transfer. The thermal production of vector DM through this operator was studied in Ref.~\cite{Yamashita:2024krp} in an effective description. The operator violates CP, and a theory that generates it is therefore expected to induce electric dipole moments (EDMs). Whether the two effects are compatible can only be answered in a model for the origin of the operator.

In this paper we study such a model. The DM consists of the three gauge bosons $V=(V^\pm,V^0)$ of an SU(2)$_D$ gauge symmetry broken by a dark Higgs doublet $H_D$~\cite{Hambye:2008bq}.
Dark leptons that are doublets of SU(2)$_D$, one of which is also a doublet of SU(2)$_L$, have complex Yukawa couplings to the SM Higgs doublet $H$. Their loops generate both $|H|^2V^a_{\mu\nu}V^{a\mu\nu}$ and $|H|^2V^a_{\mu\nu}\tilde V^{a\mu\nu}$, and one phase determines the ratio of the two.

The ingredients of the model are known separately.
Loops of vector-like fermions in the fundamental representation of a non-Abelian group with complex Yukawa couplings were shown to generate both operators in Ref.~\cite{Juknevich:2009gg}. There the gauge group confines, and the subject is the decay of glueballs.
A radiative Higgs portal for the vector DM of a U(1)$'$ gauge symmetry was constructed in Ref.~\cite{DiFranzo:2015nli} without CP violation, and the case in which the lightest fermion in the loop is a second DM component was studied in Ref.~\cite{DiFranzo:2016uzc}.
SU(2)$_D$ vector DM that is connected to the SM by vector-like fermions was studied in Ref.~\cite{Belyaev:2022shr}. There the fermions are singlets of SU(2)$_L$ and mix with SM fermions through a Yukawa coupling to the dark Higgs doublet, and the DM is stabilized by a global U(1) symmetry. In a related model, CP-violating Yukawa couplings of SU(2)$_L$-singlet fermions to the dark Higgs doublet induce an EDM of the vector DM at one loop~\cite{Hisano:2020qkq}. A model with SU(2)$_D$-doublet vector-like leptons that mix with the SM leptons, in which the isospin-charged gauge bosons $V^\pm$ are the DM, was proposed in Ref.~\cite{Kim:2022zhj} to explain the muon $g-2$ and the $W$ boson mass. In our model the dark leptons couple to the SM Higgs doublet, and the CP phase of these couplings is the central parameter.
CP-odd couplings of the Higgs boson to dark vectors that are not DM were considered in Refs.~\cite{Davoudiasl:2013aya,deLima:2020glo}, and the electron EDM induced by the same type of dark sector for the gauge boson of lepton number in Ref.~\cite{deLima:2020glo}.
SU(2) vector DM with a coupling $V^a_{\mu\nu}\tilde V^{a\mu\nu}$ to an axion-like particle was proposed in Ref.~\cite{Afzalzadeh:2026axion}.
To our knowledge, the present work is the first study of non-Abelian vector DM from a spontaneously broken SU(2)$_D$ that couples to the SM through the CP-violating operator $|H|^2V^a_{\mu\nu}\tilde V^{a\mu\nu}$ generated by loops of dark leptons.

Our main result is the role of the CP phase. Near the Higgs resonance, the relic abundance can be obtained for any phase, because both the CP-even and the CP-odd couplings contribute to the resonant annihilation, whose rate is determined to a good approximation by the partial width of $h\to VV$. The phase then determines where the model is visible. For small phases it is the DM itself that scatters on nuclei. The resonance allows a small coupling in this case, which keeps the scattering rate below the present limits for $m_V$ close to $m_h/2$. For large phases this scattering is suppressed, and the electron EDM takes over. The invisible decay $h\to VV$ depends only weakly on the phase.
The phase also has a consequence for the dark leptons themselves. The lightest one acquires an EDM at one loop, through which it scatters on nuclei by photon exchange. If it were stable, even a small relic population of it would be excluded by direct detection for large phases. In this case it has to decay, which is possible through a tiny coupling to the SM leptons. The same coupling also allows the neutral component $V^0$, and in general also $V^\pm$, to decay, but their widths are of higher order in this coupling. We show that the dark lepton can disappear before today while $V$ remains stable on cosmological time scales.

The paper is organized as follows. Section~\ref{sec:model} defines the model and the effective couplings. Section~\ref{sec:relic} describes the relic abundance, and Section~\ref{sec:obs} the observables. Section~\ref{sec:present} gives the present constraints from experiment and theory, and Section~\ref{sec:future} the prospects of future experiments. Section~\ref{sec:summary} discusses the open theoretical issues and the signals at colliders, and summarizes the paper.

%%%%%%%%%%%%%%%%%%%%%%%%%%%%%%
\section{Model}\label{sec:model}

In this section we define the model and its symmetries, derive the masses and couplings of the dark leptons, and give the effective couplings of $V$ to the Higgs boson.

\subsection{Fields and Lagrangian}\label{sec:lag}

We extend the SM by an SU(2)$_D$ gauge symmetry with gauge fields $V^a_\mu$ ($a=1,2,3$), coupling $g_D$ and $\alpha_D=g_D^2/4\pi$, by a scalar doublet $H_D$, and by two vector-like fermions $\Psi$ and $\chi$. We define $V^\pm=(V^1\mp iV^2)/\sqrt2$ and $V^0=V^3$. The representations are listed in Table~\ref{tab:fields}. The Lagrangian is
\begin{align}
\mathcal L=\mathcal L_{\rm SM}&-\frac14V^a_{\mu\nu}V^{a\mu\nu}+|D_\mu H_D|^2+\bar\Psi(i\gamma^\mu D_\mu-m_\Psi)\Psi+\bar\chi(i\gamma^\mu D_\mu-m_\chi)\chi\nonumber\\
&-\left[y\,\overline{\Psi_L}\tilde H\chi_R+y'\,\overline{\chi_L}\tilde H^\dagger\Psi_R+{\rm h.c.}\right]-V(H,H_D),
\label{eq:lag}
\end{align}
with $\tilde H=i\sigma^2H^*$ and
\begin{align}
V(H,H_D)\supset\lambda_D(H_D^\dagger H_D)^2+\lambda_{HD}\,H^\dagger H\,H_D^\dagger H_D .
\label{eq:pot}
\end{align}
Field redefinitions remove all phases except one,
\begin{align}
\phi=\arg\left(y\,y'\,m_\Psi^*m_\chi^*\right),
\end{align}
and we take $m_\Psi,m_\chi>0$ in what follows. For simplicity we set $|y|=|y'|\equiv y$ in the numerical analysis.
All fermions are vector-like, so that there are no gauge anomalies, including the global SU(2) anomaly. The heavy states in $\Psi$ couple to the electroweak gauge bosons with full strength, which generates the EDMs discussed below, whereas the vectors $V$ carry no SM charges.

\begin{table}[t]
\centering
\begin{tabular}{lcccc}
\toprule
 & $\Psi=(N^0,E^-)$ & $\chi$ & $H_D$ & $H$\\
\midrule
SU(2)$_D$ & $\bm2$ & $\bm2$ & $\bm2$ & $\bm1$\\
SU(2)$_L$ & $\bm2$ & $\bm1$ & $\bm1$ & $\bm2$\\
U(1)$_Y$ & $-1/2$ & $0$ & $0$ & $1/2$\\
Dark-lepton number & $1$ & $1$ & $0$ & $0$\\
\bottomrule
\end{tabular}
\caption{New fields and the SM Higgs doublet. $\Psi$ and $\chi$ are vector-like. The dark-lepton number is broken only by the coupling $y_\ell$ of Eq.~\eqref{eq:yl}.}
\label{tab:fields}
\end{table}

The vacuum expectation value (VEV) of the dark Higgs field, $\langle H_D\rangle=(0,v_D/\sqrt2)$, gives the common mass $m_V=g_Dv_D/2$ to the three gauge bosons. It does not enter the generation of the operators $|H|^2V^a_{\mu\nu}V^{a\mu\nu}$ and $|H|^2V^a_{\mu\nu}\tilde V^{a\mu\nu}$. These arise from the Yukawa couplings $y$ and $y'$ of the dark leptons to the \emph{SM} Higgs doublet, Eq.~\eqref{eq:lag}, and are present even for unbroken SU(2)$_D$.

We make two assumptions. First, we set $\lambda_{HD}=0$ at the weak scale, so that $h$ does not mix with the dark Higgs boson $h_D$ and has no tree-level coupling to $V$. No symmetry protects this choice, as discussed in Section~\ref{sec:summary}.
Second, we assume that the dark-lepton number of Table~\ref{tab:fields} is broken only by a very small coupling $y_\ell$. Gauge invariance allows the renormalizable term $y_\ell\,\bar\ell_L(H_D^\dagger\Psi_R)$ with an SM lepton doublet $\ell_L$, and also the one with $H_D$ replaced by $\tilde H_D=i\tau^2H_D^*$. It is not written in Eq.~\eqref{eq:lag} and is discussed in Section~\ref{sec:decay}.
Without it the lightest dark lepton would be stable, which is excluded for large CP phases (Section~\ref{sec:dd}). For $|y_\ell|$ in the window given in Section~\ref{sec:decay}, at most of order $10^{-12}$, it decays early enough, and $V$ is stable on cosmological time scales. Such a small value is technically natural, because dark-lepton number is restored for $y_\ell=0$. The coupling plays no role in any other process considered here.

For $y_\ell=0$, the renormalizable Lagrangian has an accidental custodial symmetry SU(2)$_C$, which acts on $(\tilde H_D,H_D)$ from the right and survives the breaking of SU(2)$_D$ in combination with the gauge group. The three components of $V$ form a triplet and the components of the dark leptons form doublets. The bosons $V$ are therefore degenerate and stable~\cite{Hambye:2008bq} as long as they are lighter than the dark leptons. We also take the dark Higgs boson $h_D$ to be sufficiently heavier than $V$, so that $VV\to Vh_D$ and $VV\to h_Dh_D$ are suppressed (Section~\ref{sec:theory}).
Both $V^a_{\mu\nu}V^{a\mu\nu}$ and $V^a_{\mu\nu}\tilde V^{a\mu\nu}$ are singlets of SU(2)$_C$, so that the stability of $V$ is not affected by the violation of CP. This is in contrast to SU($N$) models with $N\geq3$, where CP conservation in the scalar potential is used to stabilize the DM~\cite{Gross:2015cwa}.
The coupling $y_\ell$ breaks SU(2)$_C$ and gives $V$ a finite but extremely long lifetime. The lightest dark lepton is populated in the early Universe and decays, so that the DM today consists of $V$ alone.

\subsection{Dark-lepton masses and couplings}\label{sec:masses}

After electroweak symmetry breaking with $v=246$~GeV, the neutral dark leptons have the mass matrix
\begin{align}
-\mathcal L\supset(\overline{N^0_L},\overline{\chi_L})\,\mathcal M\begin{pmatrix}N^0_R\\ \chi_R\end{pmatrix}+{\rm h.c.},\qquad
\mathcal M=\begin{pmatrix}m_\Psi&\frac{|y|v}{\sqrt2}e^{i\phi}\\ \frac{|y'|v}{\sqrt2}&m_\chi\end{pmatrix},
\end{align}
while the charged state $E^-$ keeps the mass $m_\Psi$ and does not couple to the Higgs boson. We consider $m_\chi\ll m_\Psi$, for which the lighter eigenstate $N$ is mostly $\chi$. Its couplings are
\begin{align}
\mathcal L\supset-h\,\bar N(a+ib\gamma_5)N-\frac{g_2}{2\cos\theta_W}\,c_V\,\bar N\gamma^\mu N\,Z_\mu+\dots,\qquad a+ib\equiv g\,e^{i\theta},\qquad g\simeq\eta\,\frac{|yy'|v}{m_\Psi}.
\label{eq:hNN}
\end{align}
The couplings $y$ and $y'$ are defined at the renormalization scale $m_\Psi$, and $m_N$ and $g$ at the scale $m_V$. Unless stated otherwise, $\alpha_D$ denotes its value at $m_V$. The one-loop running between the two scales due to SU(2)$_D$ gives the factor $\eta=[\alpha_D(m_V)/\alpha_D(m_\Psi)]^{9/26}$, with $\eta\simeq1.5$--1.6 for $\alpha_D(m_V)=0.5$ and $m_\Psi=5$--20~TeV. Unlike for the SM fermions, $m_N$ and $g$ are independent parameters. The Higgs boson changes $m_N$ by at most about $gv/2$, which is 12~GeV for $g=0.1$, and $m_N$ comes mainly from the vector-like mass $m_\chi$.
The phase $\theta$ is defined in the basis in which $m_N$ is real and positive. For $\theta=0$ the coupling to the Higgs boson conserves CP, and for $\theta=90^\circ$ it is purely CP-odd. It is the physical phase on which the observables depend, and we use it instead of $\phi$.

The heavier eigenstate, which we denote by $N_2$ (with $N\equiv N_1$), has a mass close to $m_\Psi$. Its contribution to the coupling of the Higgs boson to $V$ is suppressed by about $m_N/m_\Psi$ relative to that of $N$, and we neglect it. It is included in the electron EDM (Section~\ref{sec:eedm}).

The mixing that generates $g$ also couples $N$ to the $Z$ boson. For $m_\Psi\gg m_N$ the coupling, which is not renormalized by SU(2)$_D$, is
\begin{align}
c_V\simeq\frac{(|y|^2+|y'|^2)v^2}{4m_\Psi^2}\geq\frac{|yy'|v^2}{2m_\Psi^2}\simeq\frac{g^2}{2\eta^2|yy'|} .
\label{eq:cV}
\end{align}
This coupling enters the thermal history in Section~\ref{sec:relic}. A Majorana mass term for the single doublet $\chi$ vanishes by antisymmetry, and $N$ is a Dirac fermion. It can therefore have an EDM.

\subsection{Effective couplings to the vectors}\label{sec:eff}

\begin{figure}[t]
\centering
\includegraphics[width=0.98\textwidth]{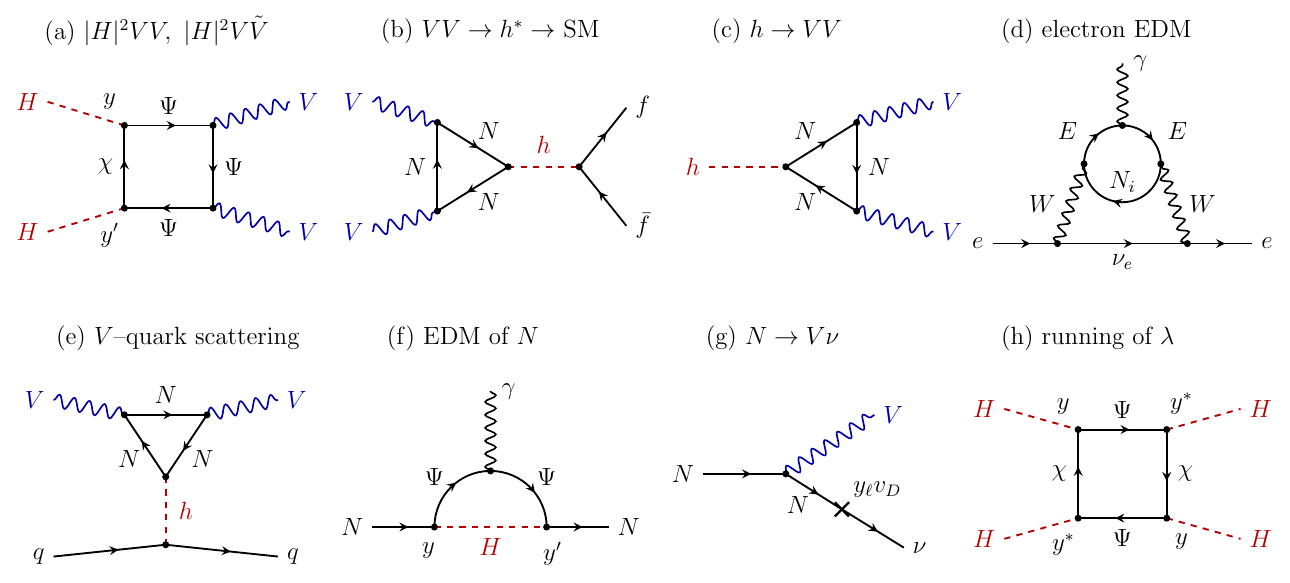}
\caption{Representative Feynman diagrams. (a)~Dark-lepton loop that generates $|H|^2V^a_{\mu\nu}V^{a\mu\nu}$ and $|H|^2V^a_{\mu\nu}\tilde V^{a\mu\nu}$ through the Yukawa couplings $y$ and $y'$ to the SM Higgs doublet. (b)~Annihilation of $V$ through the Higgs resonance. (c)~Invisible Higgs decay. (d)~Electron EDM, where $N_i$ are the neutral mass eigenstates. (e)~Spin-independent scattering of $V$. (f)~EDM of the dark lepton $N$. (g)~Decay of $N$, where the cross denotes the mixing induced by $y_\ell$. (h)~Box diagram that reduces the Higgs quartic coupling $\lambda$; the diagram with $y'$ has the same form. Diagrams~(a) and~(h) and the loop in~(f) are drawn in terms of the fields before electroweak symmetry breaking, and the other dark leptons are mass eigenstates, with $N\equiv N_1$. The external $N$ in~(f) is mostly $\chi$, up to a small mixing with $\Psi$. For each process, only one way of attaching the gauge bosons is shown; the others are included in the calculation.}
\label{fig:feynman}
\end{figure}

The diagrams of the model that are relevant below are shown in Fig.~\ref{fig:feynman}. Diagram~(a) generates the portal. When all dark leptons are heavy, the coupling follows from the dependence of $\det\mathcal M$ on the Higgs field and from the chiral anomaly~\cite{Juknevich:2009gg},
\begin{align}
\mathcal L_{\rm eff}=-\frac{\alpha_D}{12\pi}\frac{|yy'|\cos\phi}{m_\Psi m_\chi}\,|H|^2V^a_{\mu\nu}V^{a\mu\nu}-\frac{\alpha_D}{8\pi}\frac{|yy'|\sin\phi}{m_\Psi m_\chi}\,|H|^2V^a_{\mu\nu}\tilde V^{a\mu\nu}
\label{eq:eft}
\end{align}
at leading order in $v^2/(m_\Psi m_\chi)$, where $\tilde V^{a\mu\nu}=\frac12\epsilon^{\mu\nu\rho\sigma}V^a_{\rho\sigma}$. The overall sign of the CP-odd term depends on the sign conventions for $\gamma_5$ and $\epsilon^{\mu\nu\rho\sigma}$ and is not observable here. At this order $\theta\simeq\phi+180^\circ$, up to a small shift from the contribution of the Higgs boson to the phase of $m_N$.

In the region of interest $N$ is almost as light as $V$, and Eq.~\eqref{eq:eft} is not sufficient. The loop of $N$ then dominates, and we write the coupling of one Higgs boson as
\begin{align}
\mathcal L\supset\frac hv\left(\kappa_eV^a_{\mu\nu}V^{a\mu\nu}+\kappa_oV^a_{\mu\nu}\tilde V^{a\mu\nu}\right),\qquad
\kappa_e=\frac{\alpha_D}{12\pi}\frac{a\,v}{m_N}F_S,\qquad\kappa_o=\frac{\alpha_D}{8\pi}\frac{b\,v}{m_N}F_P .
\label{eq:kappa}
\end{align}
The form factors depend on the physical masses and on the squared momentum $q^2=(k_1+k_2)^2$ carried by the Higgs boson. It equals the Mandelstam variable $s$ in the annihilation $VV\to h^*\to$~SM, $m_h^2$ in the decay $h\to VV$, and $t\simeq0$ in the scattering of $V$ on nuclei (Fig.~\ref{fig:feynman}(b), (c), and (e)). Here $k_1$ and $k_2$ are the momenta of the two vectors, both taken as outgoing. The form factors are
\begin{align}
F_P&=2m_N^2\int_0^1\!dx\int_0^{1-x}\!dy\,\frac1\Delta,\qquad
F_S=3m_N^2\int_0^1\!dx\int_0^{1-x}\!dy\,\frac{1-4xy-2x(1-2x)\,m_V^2/k_1\!\cdot\!k_2}{\Delta},\nonumber\\
\Delta&=m_N^2-\left[x(1-x)+y(1-y)\right]m_V^2-2xy\,k_1\!\cdot\!k_2,\qquad k_1\!\cdot\!k_2=\frac{q^2}2-m_V^2 .
\label{eq:FF}
\end{align}
Both approach unity for $m_N\to\infty$, and $F_S$ reduces to the standard result for massless vectors when $m_V\to0$. The CP-even amplitude for two vectors with polarization indices $\mu$ and $\nu$ has two structures, $k_1\!\cdot\!k_2\,g^{\mu\nu}$ and $k_2^\mu k_1^\nu$. $F_S$ is the form factor of the first one, which dominates near the threshold $q^2=4m_V^2$, where the vectors are slow. The form factor of the second structure is numerically close to $F_S$, with a difference of less than 4\% for $57\leq m_V\leq62.5$~GeV and $63.5\leq m_N\leq80$~GeV, and both are included in our calculation.
At $q^2=m_h^2$ with $m_V=62$~GeV we find $F_P=1.86$ and $F_S=1.56$ for $m_N=70$~GeV, and $F_P=2.58$ and $F_S=1.85$ for $m_N=64$~GeV. At $q^2=0$, relevant for direct detection, $F_S=1.19$ for $m_N=70$~GeV.

%%%%%%%%%%%%%%%%%%%%%%%%%%%%%%
\section{Relic abundance}\label{sec:relic}

In this section we determine the coupling $g$ that reproduces the observed DM abundance. We solve the coupled Boltzmann equations for $V$ and $N$, and include two effects that are important near the Higgs resonance, the departure of the temperature of $V$ from that of the SM bath and the attraction between the vectors.

\subsection{Coupled Boltzmann equations}\label{sec:boltz}

\begin{figure}[t]
\centering
\includegraphics[width=0.99\textwidth]{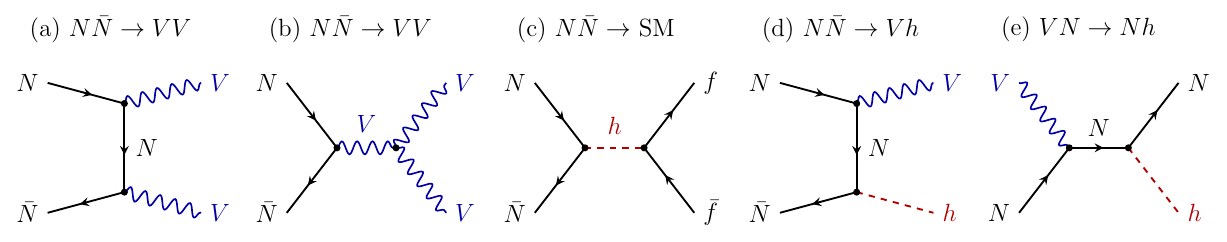}
\caption{Representative tree-level diagrams for the processes of Eq.~\eqref{eq:proc} that involve $N$. (a), (b)~$N\bar N\to VV$ through the exchange of $N$ and of $V$. (c)~$N\bar N\to{\rm SM}$ through the Higgs boson. (d)~$N\bar N\to Vh$. (e)~$VN\to Nh$. The diagrams with the two bosons attached to the $N$ line in the opposite order in (a), (d) and (e) are not shown, but are included in the calculation. The process $VV\to h^*\to{\rm SM}$ is shown in Fig.~\ref{fig:feynman}(b).}
\label{fig:relic}
\end{figure}

The relevant processes, shown in Figs.~\ref{fig:feynman}(b) and~\ref{fig:relic}, are
\begin{align}
VV\to h^*\to{\rm SM},\qquad N\bar N\to VV,\qquad N\bar N\to{\rm SM},\qquad N\bar N\to Vh,\qquad VN\to Nh .
\label{eq:proc}
\end{align}
We solve the coupled equations for the number densities of $V$, summed over three isospin components and three polarizations, and of $N+\bar N$, including the inverse reactions, with cross sections computed from the tree-level amplitudes and, for the first process, from Eq.~\eqref{eq:kappa}. The sum of both abundances is required to reproduce $\Omega h^2=0.12$~\cite{Planck:2018vyg}, which determines $g$ for given $m_V$, $m_N$, $\alpha_D$, $y$ and $\theta$. The later decay of each $N$ into one $V$ (Section~\ref{sec:decay}) does not change this sum at the relevant precision. We assume that there is no initial asymmetry in the dark-lepton number, and use $m_h=125.2$~GeV and a width of the SM Higgs boson of 4.1~MeV. We fix the effective number of degrees of freedom to $g_*\simeq85$--$90$. Using its temperature dependence~\cite{Saikawa:2018rcs} instead raises, for $m_V\lesssim62$~GeV, the required coupling $g$ by about 5\%, the branching ratio by up to about 10\%, and the electron EDM by up to about 15\%. The limits on $m_V$ change by at most 0.2~GeV, and our conclusions are unchanged.

For $m_V<m_h/2$ the first process is dominated by the pole of the Higgs propagator, which selects the relative velocity $v_{\rm res}\simeq2(1-4m_V^2/m_h^2)^{1/2}$.
The CP-even coupling contributes in the $s$ wave and the CP-odd coupling in the $p$ wave. Both can produce the observed abundance, because at the resonance the annihilation rate depends on the couplings, to a good approximation, only through the partial width
\begin{align}
\Gamma(h\to VV)=\frac{3m_h^3\beta}{4\pi v^2}\left[\kappa_o^2\beta^2+\kappa_e^2\left(1-4\frac{m_V^2}{m_h^2}+6\frac{m_V^4}{m_h^4}\right)\right],\qquad\beta=\sqrt{1-\frac{4m_V^2}{m_h^2}} .
\label{eq:width}
\end{align}
There is therefore no lower bound on $\theta$ from the relic abundance.

The dark lepton annihilates efficiently into $VV$ when $m_N>m_V$. For $m_N=70$~GeV, $m_V=62$~GeV and $\alpha_D=0.5$, its fraction of the DM density before its decay is $4\times10^{-4}$.

Away from the resonance a much larger coupling is required in general. Smaller masses are excluded by the limit on $h\to VV$ (Section~\ref{sec:exp}). For $\alpha_D=0.5$--0.7, $y\leq2$ and $m_N\geq1.13\,m_V$, we estimate that masses of 63--300~GeV are excluded for any phase by direct detection or by the electron EDM. If $N$ is closer in mass to $V$, the coannihilation process $VN\to Nh$ allows smaller couplings, and masses above about 120~GeV can remain viable. We do not consider this case here.

\subsection{Temperature of the vectors}\label{sec:temp}

Near the resonance, the coupling to the SM can be too weak to keep the DM in kinetic equilibrium during freeze-out~\cite{Binder:2017rgn,Binder:2021bmg,Abe:2021jcz}. The DM then becomes colder than the SM bath. For $m_V<m_h/2$ only sufficiently energetic pairs reach the resonance, so that fewer pairs can annihilate and the annihilation is less efficient. The coupling that reproduces the relic abundance is then larger than in a calculation that assumes kinetic equilibrium, by up to a factor of 2 for Higgs-portal vector DM~\cite{Arcadi:2026kin}.
In our model, elastic scattering among the vectors is fast because of the large $\alpha_D$, so that they keep a thermal distribution with their own temperature $T_V$. We solve an equation for $T_V$ together with the density of $V$. It contains the cooling by expansion, the energy removed and injected by resonant annihilation and its inverse, and the elastic scattering on SM fermions through Higgs exchange of $V$ and $N$ and $Z$ exchange of $N$. The last process heats $V$ as well, since $V$ and $N$ scatter rapidly on each other.

To quantify this effect in our model, we solve these equations for $\alpha_D=0.5$ and $y=1.2$ to 2. We find that kinetic decoupling occurs at $m_V/T\simeq40$--80 in the region allowed by experiments (Section~\ref{sec:exp}). This is much earlier than for a typical weakly interacting massive particle, which stays in kinetic equilibrium until long after freeze-out, but still later than the main phase of chemical freeze-out. The effect on the relic abundance is therefore moderate. Compared with a calculation that assumes $T_V=T$, the partial width in Eq.~\eqref{eq:width} has to be increased by a factor between 1.0 and 1.4. This factor is included in all results.

\subsection{Attraction between the vectors}\label{sec:somm}

The exchange of $V$ between two slow vectors is attractive in the isospin-singlet channel, in which the annihilation takes place. This channel contains $V^+V^-$ and $V^0V^0$, which are converted into each other by the exchange of $V^\pm$. The potential is
\begin{align}
U(r)=-\frac{2\alpha_D}{r}\,e^{-m_Vr} .
\label{eq:pot2}
\end{align}
It enhances the annihilation rate (Sommerfeld effect)~\cite{Hisano:2004ds}. The exchange of $h_D$ is also attractive, but for $m_{h_D}\gtrsim1.5\,m_V$ it is weaker than Eq.~\eqref{eq:pot2} by more than a factor of 10 at $r\geq1/m_V$, and we neglect it. Because the mediator $V$ in Eq.~\eqref{eq:pot2} is the DM particle itself, the range of the potential equals the Compton wavelength of $V$. The nonrelativistic potential is not reliable at distances $r<1/m_V$, where the relevant momenta exceed $m_V$, and most of the enhancement of the $s$ wave originates there. The $p$ wave is less sensitive to this region because of the centrifugal barrier.
We therefore compare three treatments:
\begin{itemize}
\setlength{\itemsep}{0pt}
\item[(i)] no enhancement;
\item[(ii)] the potential of Eq.~\eqref{eq:pot2}, held constant at $U(1/m_V)$ for $r<1/m_V$;
\item[(iii)] the potential of Eq.~\eqref{eq:pot2} at all distances.
\end{itemize}
For $\alpha_D=0.5$ and $m_V=62$~GeV, the enhancement factors at $v_{\rm res}$ are 1, 3.4 and 12 in the $s$ wave and 1, 1.5 and 2.0 in the $p$ wave. We use~(ii) as our central choice, and show results for~(i) and~(iii) as a measure of the uncertainty. The same treatments are applied to $N\bar N\to VV$ with the singlet strength $3\alpha_D/4$.

The enhancement acts in the same way on $VV\to h^*$ at $s=m_h^2$ and on the final state of $h\to VV$. The relation between the relic abundance and the branching ratio is therefore almost independent of it. The couplings $\kappa_e$ and $\kappa_o$, and with them all other signals, decrease when the enhancement grows.

%%%%%%%%%%%%%%%%%%%%%%%%%%%%%%
\section{Observables}\label{sec:obs}

In this section we give the expressions for the observables and the experimental inputs, and show that $N$ has to decay for large CP phases. The numerical results are presented in Sections~\ref{sec:present} and \ref{sec:future}.

\subsection{Invisible Higgs decay}
The decay $h\to VV$ (Fig.~\ref{fig:feynman}(c)) is invisible. The present limit is ${\rm BR}<0.107$ at 95\% confidence level (C.L.), obtained by ATLAS from 139~fb$^{-1}$ of data at $\sqrt s=13$~TeV combined with the data at 7 and 8~TeV~\cite{ATLAS:2023tkt}. We use the projections 2.5\% for the High-Luminosity LHC (HL-LHC) at $\sqrt s=14$~TeV with 3~ab$^{-1}$ for each of ATLAS and CMS~\cite{Cepeda:2019klc} and 0.15\% for the FCC-ee at $\sqrt s=240$~GeV with 10.8~ab$^{-1}$~\cite{Desai:2026fcc}, which we take as a representative Higgs factory. A similar reach is expected at the ILC~\cite{Potter:2022ilc}.

\subsection{Electron EDM}\label{sec:eedm}
The dark leptons induce an electron EDM through the two-loop diagram with two $W$ bosons and a photon, shown in Fig.~\ref{fig:feynman}(d). The charged state $E^-$ has no coupling to the Higgs boson, so that there is no contribution in which a Higgs boson is exchanged together with a photon or a $Z$ boson.
From the result of Ref.~\cite{Giudice:2005rz}, with a factor of 2 for the SU(2)$_D$ components, we obtain
\begin{align}
\frac{d_e}{e}=\frac{\alpha^2m_em_\Psi}{16\pi^2\sin^4\theta_W\,m_W^4}\sum_{i=1,2}m_i\,{\rm Im}(L_iR_i^*)\int_0^1\!\frac{dx}{1-x}\,\frac{\ln\xi_i}{\xi_i-1},\qquad
\xi_i=\frac{x\,m_\Psi^2+(1-x)m_i^2}{x(1-x)\,m_W^2},
\label{eq:edm}
\end{align}
where $L_i$ and $R_i$ are the $N^0$ components of the left- and right-handed mass eigenstates with mass $m_i$, evaluated at the scale $m_\Psi$, and we use $\alpha=1/128$ and $\sin^2\theta_W=0.231$. This agrees with the expression given in Ref.~\cite{Abe:2017glm}. The present limit is $|d_e|<4.1\times10^{-30}\,e$~cm at 90\% C.L.~\cite{Roussy:2022cmp}. For the future reach we take $10^{-31}\,e$~cm as a benchmark. This is the sensitivity goal of the planned Imperial III experiment with YbF molecules~\cite{Athanasakis-Kaklamanakis:2025xcg}, and is representative of the goals of next-generation experiments with molecules on a time scale of 5--10 years~\cite{Athanasakis-Kaklamanakis:2025xcg,Alarcon:2022ero}.

At fixed $y$ one has $m_\Psi\propto1/g$ from Eq.~\eqref{eq:hNN}, and the EDM grows approximately as $g^3\sin\theta/y^4$ up to logarithms. Since $g$ is fixed by the relic abundance, the EDM depends strongly on the treatment of the attraction between the vectors, whereas the branching ratio is almost independent of it (Section~\ref{sec:somm}).

\subsection{Direct detection}\label{sec:dd}
For $V$, only the CP-even coupling contributes at zero momentum transfer (Fig.~\ref{fig:feynman}(e)). The spin-independent cross section per nucleon is
\begin{align}
\sigma_V=\frac{\mu^2}{\pi}\left(\frac{2\kappa_e^{(0)}m_V\,f_N\,m_{\cal N}}{v^2m_h^2}\right)^2\propto g^2\cos^2\theta,
\label{eq:sigV}
\end{align}
where $\kappa_e^{(0)}$ is evaluated at $q^2=0$, $m_{\cal N}$ is the nucleon mass, $\mu$ the reduced mass, and $f_N=0.30$~\cite{Cline:2013gha}.

We compare with the published 90\% C.L.\ limit of the LUX-ZEPLIN (LZ) experiment~\cite{LZ:2024zvo}, interpolated between the tabulated masses. It is strongest at 40~GeV, where it is $2.2\times10^{-48}$~cm$^2$, and amounts to $2.5\times10^{-48}$~cm$^2$ at 62~GeV and $2.7\times10^{-48}$~cm$^2$ at 70~GeV. For the planned XENON-LUX-ZEPLIN-DARWIN (XLZD) experiment we use the projected 90\% C.L.\ exclusion for an exposure of 200 tonne-years, which we have read off from Fig.~2 (left) of Ref.~\cite{XLZD:2024nsu} with an accuracy of about 3\%. It is $2.6\times10^{-49}$~cm$^2$ at 62~GeV.

\paragraph*{The dark lepton $N$.}
The complex Yukawa couplings also induce an EDM of $N$ at one loop (Fig.~\ref{fig:feynman}(f)). The photon couples to the charged component of $\Psi$ and to that of $H$, and the two contributions are equal and add up for $m_\Psi\gg m_W$. We find
\begin{align}
\frac{|d_N|}{e}=\frac{|yy'|\sin\theta}{16\pi^2m_\Psi}\,\eta^{-1/3}\simeq\frac{g\sin\theta}{16\pi^2v}\,\eta^{-4/3},
\label{eq:dN}
\end{align}
where $\eta^{-1/3}$ is the running of the dipole operator due to SU(2)$_D$ between $m_\Psi$ and $m_V$. The loop agrees with the general result of Ref.~\cite{Hisano:2018bpz}. The scattering of $N$ on a nucleus of charge $Z$ is enhanced at small recoil energy $E_R$,
\begin{align}
\frac{d\sigma_N}{dE_R}=\frac{4\pi\alpha^2Z^2F^2(E_R)}{v_{\rm rel}^2\,E_R}\left(\frac{d_N}{e}\right)^2 ,
\label{eq:sigN}
\end{align}
where $v_{\rm rel}$ is the velocity of $N$ and $F$ the nuclear form factor.
For $m_V=62$~GeV, $m_N=70$~GeV, $\alpha_D=0.5$, $y=1.2$ and $\theta=90^\circ$ we obtain $|d_N|=2.9\times10^{-20}\,e$~cm. The PandaX-4T experiment limits the EDM of a particle that makes up all of the DM to $1.2\times10^{-23}\,e$~cm at its most sensitive masses of 20--40~GeV~\cite{PandaX:2023toi}. The scattering rate is proportional to the abundance and to $d_N^2$. If $N$ were stable, its rate, computed with the recoil spectrum of Eq.~\eqref{eq:sigN}, the standard halo model and a threshold of 5~keV, would therefore exceed the LZ limit by a factor of $2\times10^4$, although $N$ makes up only a fraction of $4\times10^{-4}$ of the DM (Section~\ref{sec:boltz}). The magnetic dipole moment and the exchange of the $Z$ boson through the coupling of Eq.~\eqref{eq:cV} are much less important.

A stable $N$ would thus restrict $\theta$ (or $180^\circ-\theta$) to below $0.7^\circ$ at $m_V=60$~GeV and $1.8^\circ$ at 62~GeV for $\alpha_D=0.5$, $m_N=70$~GeV and $y=1.2$. At $m_V=62$~GeV the upper limit on $\theta$ is below $8^\circ$ for all $0.3\leq\alpha_D\leq0.7$, $64\leq m_N\leq80$~GeV and $1.2\leq y\leq3$. A larger $y$ does not help, because Eq.~\eqref{eq:dN} depends mainly on $g$, which is fixed by the relic abundance. In a model with large CP phases $N$ has to decay.

\subsection{Decay of $N$ and lifetime of $V$}\label{sec:decay}
We therefore include the term
\begin{align}
-\mathcal L\supset y_\ell\,\bar\ell_L(H_D^\dagger\Psi_R)+{\rm h.c.}\,,\qquad \epsilon\equiv\frac{|y_\ell|\,v_D}{\sqrt2\,m_\Psi} .
\label{eq:yl}
\end{align}
It conserves the sum of lepton and dark-lepton number, and the SM neutrinos stay massless. Diagonalizing the mass matrix of $(\nu,N^0,\chi)_L$ and $(N^0,\chi)_R$ to first order in $\epsilon$, we find that the massless neutrino is $\hat\nu_L\simeq\nu_L+U_{N^0}N^0_L+U_\chi\chi_L$, where $\nu_L$ belongs to the lepton doublet in Eq.~\eqref{eq:yl} and
\begin{align}
|U_{N^0}|=\epsilon\,\frac{\eta\,m_\chi}{m_N},\qquad |U_\chi|=\epsilon\,\frac{\sqrt{\eta}\,|y|v}{\sqrt2\,m_N},
\end{align}
with $m_\chi$ defined at the scale $m_\Psi$, so that $\eta m_\chi$ is its value at $m_V$. The factor $\sqrt\eta$ in $|U_\chi|$ arises because the operator $\bar\nu_L(H_D^\dagger\chi_R)$ contains only one fermion charged under SU(2)$_D$, so that its anomalous dimension is half that of the mass. The couplings to $V^0$ that follow from this mixing are, up to phases and an overall sign,
\begin{align}
\mathcal L\supset\frac{g_D}{2}V^0_\mu\left[\left(|U_\chi|\,\bar\nu\gamma^\mu P_LN+{\rm h.c.}\right)+\left(|U_{N^0}|^2+|U_\chi|^2\right)\bar\nu\gamma^\mu P_L\nu\right],
\label{eq:Vnu}
\end{align}
where $\nu$ now denotes the massless neutrino $\hat\nu$. For $m_N>m_V$, the dark lepton decays into $V$ and a neutrino (Fig.~\ref{fig:feynman}(g)). The same mixing at second order lets $V^0$ decay,
\begin{align}
\Gamma(N\to V^0\nu)&=\frac{g_D^2}{4}|U_\chi|^2\,\frac{m_N^3}{32\pi m_V^2}\left(1-\frac{m_V^2}{m_N^2}\right)^2\left(1+\frac{2m_V^2}{m_N^2}\right)\propto|y_\ell|^2,\nonumber\\
\Gamma(V^0\to\nu\bar\nu)&=\frac{g_D^2}{4}\left(|U_{N^0}|^2+|U_\chi|^2\right)^2\frac{m_V}{24\pi}\propto|y_\ell|^4 .
\label{eq:decay}
\end{align}
The first width holds for the component of the SU(2)$_D$ doublet $N$ that mixes with the neutrino. The other component of $N$ decays into $V^\pm\nu$ with twice the width. If only one linear combination of the three SM lepton doublets $\ell_e$, $\ell_\mu$ and $\ell_\tau$ couples to the dark leptons, a global U(1) symmetry remains, which is a combination of a U(1) subgroup of SU(2)$_C$ and dark-lepton number, and under which $V^\pm$ are charged and stable. The SM particles are neutral under this symmetry, and $V^\pm$ are the lightest particles that carry its charge. Otherwise their width is also of order $|y_\ell|^4$. Decays of $V^0$ into charged leptons are suppressed by a factor of about 200 for $y=1.2$.

Because of the different powers of $y_\ell$, the two lifetimes are naturally very different. The lower limits on the lifetime of DM are typically $(1$--$5)\times10^{28}$~s over a wide range of DM masses for decays into charged leptons and other final states that produce $\gamma$ rays~\cite{Blanco:2018esa}, and weaker for decays into neutrinos at this mass~\cite{Arguelles:2022nbl}. We require conservatively $\tau_V>10^{29}$~s for all channels, which is far longer than the age of the Universe, $\tau_U\simeq4\times10^{17}$~s. For $\alpha_D=0.5$, $y=1.2$ and $\theta=90^\circ$, the lifetime of $N$ then has to be longer than $2\times10^3$~s for $m_V=62$~GeV and $m_N=70$~GeV. For $m_V=60$--62.5~GeV and $m_N=63.5$--80~GeV this lower limit varies from $3\times10^2$ to $1\times10^5$~s.
On the other hand, the scattering of $N$ has to be reduced today by a factor of up to $10^6$ in the range of parameters above, which requires $\tau_N\lesssim3\times10^{16}$~s. This leaves a window of more than eleven orders of magnitude in $\tau_N$, which corresponds to $5\times10^{-19}\lesssim|y_\ell|\lesssim2\times10^{-12}$ for the first set of masses.

In this window $N$ may decay after big bang nucleosynthesis or recombination. The neutrinos have an energy of $(m_N^2-m_V^2)/(2m_N)=7.5$~GeV for $m_N=70$~GeV, and only a fraction of $4\times10^{-5}$ of the energy of the DM is released. For relics decaying into neutrinos of this energy, the limits from big bang nucleosynthesis and the cosmic microwave background allow a contribution to the DM density of $4\times10^{-4}$ for any lifetime~\cite{Hambye:2021moy}, so that no further restriction arises.
If $y_\ell$ is close to its upper limit, the decay $V^0\to\nu\bar\nu$ gives a neutrino line at 31~GeV. Its rate is proportional to $|y_\ell|^4$ and is not predicted, because $y_\ell$ is a free parameter within the above window.

%%%%%%%%%%%%%%%%%%%%%%%%%%%%%%
\section{Present constraints}\label{sec:present}

In this section we compare the observables of Section~\ref{sec:obs}, evaluated for couplings that reproduce the relic abundance, with present data. We then discuss the constraints from theory. The reach of future experiments is the subject of Section~\ref{sec:future}.

\subsection{Experimental constraints}\label{sec:exp}

\begin{figure}[t]
\centering
\includegraphics[width=0.58\textwidth]{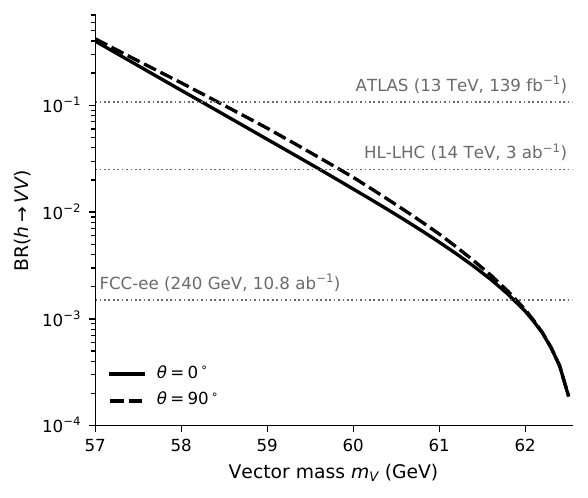}
\caption{Branching ratio of $h\to VV$ required by the relic abundance for $\alpha_D=0.5$, $m_N=70$~GeV and $y=2$, for a CP-conserving coupling ($\theta=0^\circ$) and a purely CP-odd coupling ($\theta=90^\circ$). The dotted lines are the present limit from ATLAS~\cite{ATLAS:2023tkt} and the projected sensitivities of the HL-LHC~\cite{Cepeda:2019klc} and the FCC-ee~\cite{Desai:2026fcc}.}
\label{fig:br}
\end{figure}

\paragraph*{Invisible Higgs decay.}
Figure~\ref{fig:br} shows the branching ratio, obtained from the width in Eq.~\eqref{eq:width} with the enhancement of Section~\ref{sec:somm}. It decreases from 14--16\% at 58~GeV to about 2\% at 60~GeV and 0.12\% at 62~GeV. Its dependence on the phase is weak, at most about 30\%, and arises mainly because $V$ and $N$ scatter less on the SM bath for large phases and $V$ becomes colder (Section~\ref{sec:temp}), which requires a larger width to reproduce the relic abundance. The present limit requires $m_V\gtrsim58.2$~GeV. This prediction is robust, but it is common to DM models that rely on the Higgs resonance and does not reveal the CP phase.

\begin{figure}[t]
\centering
\includegraphics[width=0.99\textwidth]{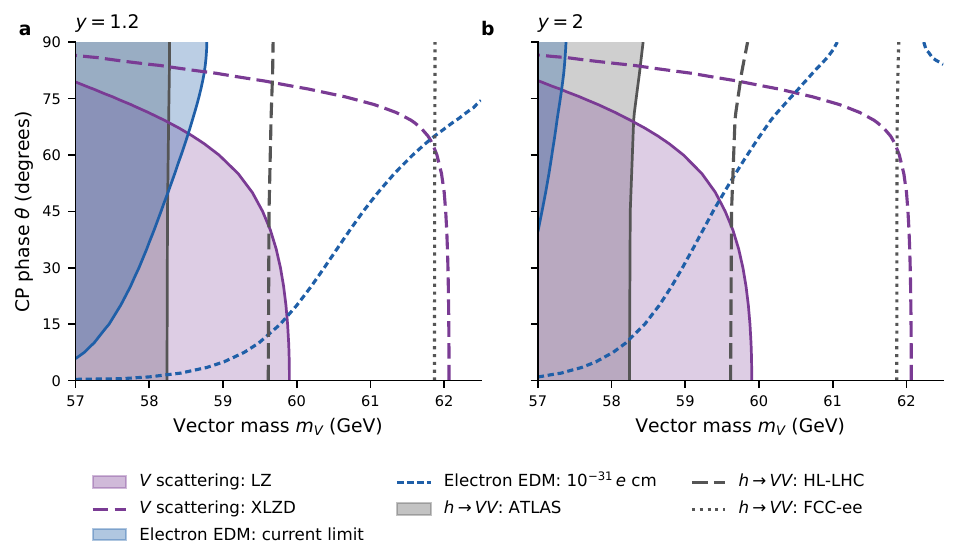}
\caption{Present limits and future reach in the plane of the vector mass and the CP phase, for $\alpha_D=0.5$, $m_N=70$~GeV, and Yukawa couplings $y=1.2$ (a) and $y=2$ (b), with treatment (ii) of the attraction (Section~\ref{sec:somm}). Every point reproduces the observed relic abundance. Shaded regions are excluded by the LZ limit on $V$ (purple)~\cite{LZ:2024zvo}, by the electron EDM (blue)~\cite{Roussy:2022cmp}, and by the ATLAS limit on $h\to VV$ (gray)~\cite{ATLAS:2023tkt}. Broken lines show the reach of XLZD~\cite{XLZD:2024nsu}, of an EDM measurement of $10^{-31}\,e$~cm~\cite{Athanasakis-Kaklamanakis:2025xcg,Alarcon:2022ero}, and of the HL-LHC~\cite{Cepeda:2019klc} and the FCC-ee~\cite{Desai:2026fcc}. The region that can be tested lies below or to the left of the purple line for $V$, above or to the left of the blue line for the EDM, and to the left of the gray lines for $h\to VV$.}
\label{fig:plane}
\end{figure}

The remaining signals depend on the phase. The shaded regions in Fig.~\ref{fig:plane} show the present limits in the plane of $m_V$ and $\theta$, obtained with our central choice for the attraction between the vectors, treatment (ii) of Section~\ref{sec:somm}. We use this choice throughout, except in Fig.~\ref{fig:attr}.

\paragraph*{Scattering of $V$.}
The signal, given by Eq.~\eqref{eq:sigV}, is proportional to $g^2\cos^2\theta$ and depends only weakly on $y$. Because the coupling $g$ required by the relic abundance increases with $\theta$, the signal decreases more slowly than $\cos^2\theta$, in particular close to $m_h/2$ (Table~\ref{tab:bench}). In the CP-conserving case, LZ excludes $m_V\lesssim59.9$~GeV. At $m_V=59$~GeV only phases above about $59^\circ$ survive. A large CP phase thus opens a region that is closed to the CP-even portal.

\paragraph*{Electron EDM.}
The signal, given by Eq.~\eqref{eq:edm}, grows with $\theta$. For $y=1.2$, the present limit of Section~\ref{sec:eedm} excludes large phases for $m_V\lesssim58.8$~GeV. Together with the LZ limit on $V$ it requires $m_V\gtrsim58.5$~GeV for any phase.

\begin{figure}[t]
\centering
\includegraphics[width=0.66\textwidth]{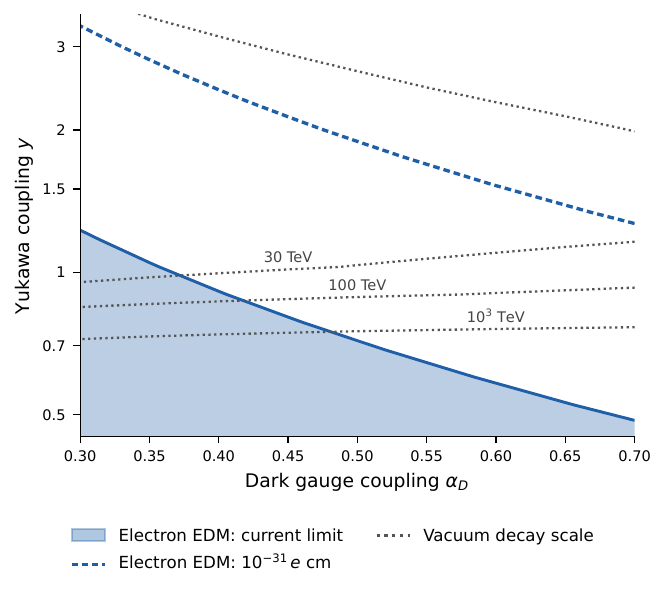}
\caption{Limits and future reach in the plane of the dark gauge coupling and the Yukawa coupling, for $m_V=62$~GeV, $m_N=70$~GeV and $\theta=90^\circ$. The shaded region is excluded by the present limit on the electron EDM~\cite{Roussy:2022cmp}, and the region below the dashed line can be tested with a sensitivity of $10^{-31}\,e$~cm~\cite{Athanasakis-Kaklamanakis:2025xcg,Alarcon:2022ero}. The dotted lines show the scale at which the decay of the electroweak vacuum becomes faster than the age of the Universe at one loop. The scale rises again for large $y$ because $m_\Psi$ increases, and the unlabeled dotted line at the upper right corresponds to 30~TeV.}
\label{fig:coupling}
\end{figure}

Figure~\ref{fig:coupling} shows the dependence on $\alpha_D$ and $y$ for a maximal phase. The electron EDM is the only experimental constraint on the couplings at this mass and phase. It requires $y\gtrsim1.2$, 0.72 and 0.49 for $\alpha_D=0.3$, 0.5 and 0.7.

\paragraph*{Indirect detection.}
During freeze-out the typical relative velocity of the vectors is about 0.5, comparable to $v_{\rm res}$ (Section~\ref{sec:boltz}), which is 0.28 at $m_V=62$~GeV. Today it is only about $10^{-3}$ in the Galactic halo and $10^{-4}$ in dwarf galaxies, so that the vectors annihilate below the resonance. The cross section is largest close to $m_h/2$ and for $\theta=0^\circ$, where it is at most $7\times10^{-28}$~cm$^3$\,s$^{-1}$ including the enhancement at low velocity. This is well below the limits from dwarf galaxies, which are of the order of $10^{-26}$~cm$^3$\,s$^{-1}$ at this mass~\cite{McDaniel:2023bju}. For a CP-odd coupling the annihilation is suppressed further by the velocity.

\begin{table}[t]
\centering
\small
\begin{tabular}{cccccccc}
\toprule
$m_V$ & $\theta$ & $y$ & $g$ & $m_\Psi$ & BR($h\to VV$) & $\sigma_V/$LZ & $|d_e|$ ($e$~cm)\\
(GeV) & & & & (TeV) & & & \\
\midrule
60 & $45^\circ$ & 1.2 & 0.091 & 5.9 & 1.7\% & 0.67 & $3.3\times10^{-31}$\\
60 & $90^\circ$ & 2.0 & 0.141 & 11.0 & 2.1\% & 0 & $2.3\times10^{-31}$\\
62 & $0^\circ$ & 1.2 & 0.026 & 22 & 0.12\% & 0.12 & 0\\
62 & $45^\circ$ & 1.2 & 0.035 & 16 & 0.12\% & 0.11 & $1.9\times10^{-32}$\\
62 & $75^\circ$ & 1.2 & 0.071 & 7.7 & 0.12\% & 0.06 & $2.2\times10^{-31}$\\
62 & $90^\circ$ & 1.2 & 0.098 & 5.5 & 0.12\% & 0 & $5.8\times10^{-31}$\\
62 & $90^\circ$ & 2.0 & 0.099 & 15.8 & 0.12\% & 0 & $8.0\times10^{-32}$\\
\bottomrule
\end{tabular}
\caption{Benchmark points for $\alpha_D=0.5$ and $m_N=70$~GeV. The cross section of $V$ is divided by the present LZ limit, which is $2.5\times10^{-48}$~cm$^2$ at both $m_V=60$ and 62~GeV (Section~\ref{sec:dd}). A ratio above 0.106 is within the reach of XLZD. Zero denotes the vanishing of the contributions considered here.}
\label{tab:bench}
\end{table}

\paragraph*{Benchmark points.}
Table~\ref{tab:bench} lists our benchmark points. The contribution to the electroweak parameter $T$ is 0.011 or smaller for all of them. The changes for the other treatments of the attraction between the vectors are given in Section~\ref{sec:dep}.

\subsection{Theoretical constraints}\label{sec:theory}

\paragraph*{Vacuum stability.}
The Yukawa couplings that generate the signals reduce the quartic coupling $\lambda$ of the SM Higgs potential $\lambda|H|^4$ above $m_\Psi$ through box diagrams with $\Psi$ and $\chi$ in the loop (Fig.~\ref{fig:feynman}(h)), in the same way as the top quark does in the SM,
\begin{align}
16\pi^2\frac{d\lambda}{d\ln\mu}\supset-4\left(|y|^4+|y'|^4\right)+8\lambda\left(|y|^2+|y'|^2\right) .
\label{eq:lam}
\end{align}
We solve the one-loop equations for $\lambda$, the Yukawa couplings and the gauge couplings, including the SM contributions, which are not shown in Eq.~\eqref{eq:lam}, and compare $\lambda$ with the condition that the lifetime of the vacuum exceeds the age of the Universe~\cite{Isidori:2001bm,Buttazzo:2013uya}. The SU(2)$_D$ gauge coupling does not enter Eq.~\eqref{eq:lam} at one loop, but it slows the growth of the Yukawa couplings and thereby raises the scale of the instability. The condition is violated at 17 to 60~TeV for the points of Table~\ref{tab:bench} with $y=1.2$, and at about 13 to 19~TeV for those with $y=2$, only slightly above $m_\Psi$ (see also Fig.~\ref{fig:coupling}).
Smaller Yukawa couplings raise the scale to $10^3$~TeV for $y\simeq0.75$. For $\alpha_D=0.5$ and $\theta=90^\circ$ this value is just above the lower limit from the electron EDM.

\paragraph*{Scalar sector.}
The process $VV\to Vh_D$ would dominate the annihilation if it were accessible. From the size of its cross section we estimate that $h_D$ has to be heavier than about $1.5\,m_V$. The corresponding quartic coupling is $\lambda_D=\pi\alpha_Dm_{h_D}^2/(2m_V^2)\simeq1.8$ for $\alpha_D=0.5$, and reaches a nonperturbative value at about 7~TeV at one loop, which is below $m_\Psi$ for most of the points in Table~\ref{tab:bench}.

\paragraph*{Strong coupling.}
The potential of Eq.~\eqref{eq:pot2} supports a bound state for $\alpha_D\gtrsim0.84$. We therefore do not use $\alpha_D>0.7$. For $\alpha_D=0.5$ the coupling decreases above $m_V$, to about 0.15 at 5~TeV, and the corresponding running is included through the factor $\eta$ in Eq.~\eqref{eq:hNN}. Higher-order corrections to the annihilation amplitudes at the scale $m_V$ are not included.

%%%%%%%%%%%%%%%%%%%%%%%%%%%%%%
\section{Future prospects}\label{sec:future}

We now turn to the region that is allowed at present and ask how much of it can be tested. We use the projected sensitivities given in Section~\ref{sec:obs}, for $h\to VV$ at the HL-LHC and the FCC-ee, for the scattering of $V$ in XLZD, and for an electron EDM measurement of $10^{-31}\,e$~cm.

\subsection{Branching ratio of the Higgs boson}\label{sec:brh}

The HL-LHC reaches 59.6--59.9~GeV and the FCC-ee about 61.9~GeV (Fig.~\ref{fig:br}). The reach is almost independent of $\theta$.

\subsection{Complementarity in the CP phase}\label{sec:compl}

Figure~\ref{fig:plane} contains our main result. Its broken lines show the future reach in the plane of $m_V$ and $\theta$. The three searches cover different parts of the plane.
XLZD reaches phases up to about $74^\circ$ at 61~GeV and about $50^\circ$ at 62~GeV. For $y=1.2$, a sensitivity of $10^{-31}\,e$~cm covers phases above $20^\circ$ at 60~GeV, $47^\circ$ at 61~GeV and $67^\circ$ at 62~GeV.
The signals of $V$ and of CP violation are complementary. The search for $V$ in direct detection loses sensitivity where the EDM gains it. At $m_V=62$~GeV and $y=1.2$, however, phases between about $50^\circ$ and $67^\circ$ are reached by neither of the two. The lower end of this gap is uncertain, because $\sigma_V$ is close to the sensitivity of XLZD there. A change of the sensitivity by 3\% moves it between about $44^\circ$ and $54^\circ$.

For $y=1.2$, the combination of all future searches covers about 88\% of the presently allowed area of the plane between 57 and 62.5~GeV. The remaining part lies above about 61.9~GeV and below about $75^\circ$. For $y=2$ the fraction is about 84\%, and the remaining part extends up to $\theta=90^\circ$, because the EDM is smaller.

A measurement of $h\to VV$ would determine $m_V$, and the comparison of the scattering rate and the EDM would then constrain the phase.

\subsection{Dependence on the couplings and on the treatment of the attraction}\label{sec:dep}

\paragraph*{Couplings.}
The dashed line in Fig.~\ref{fig:coupling} shows the future reach of the EDM, for which we take a sensitivity of $10^{-31}\,e$~cm~\cite{Athanasakis-Kaklamanakis:2025xcg,Alarcon:2022ero} (Section~\ref{sec:eedm}), in the plane of $\alpha_D$ and $y$. It reaches $y\simeq3.3$, 1.9 and 1.3 for $\alpha_D=0.3$, 0.5 and 0.7. The EDM decreases for larger $y$ and $\alpha_D$, so that it has no lower bound within the model.

The signals also depend on $m_N$, mainly through $g$. All other results in Sections~\ref{sec:present} and \ref{sec:future} are for $m_N=70$~GeV, and only here do we vary it. A heavier $N$ makes the loop that couples the Higgs boson to $V$ less effective (Eq.~\eqref{eq:kappa}), so that a larger $g$ is needed to reproduce the relic abundance. At fixed $y$ this lowers $m_\Psi$ and raises the EDM, approximately as $g^3$ (Section~\ref{sec:eedm}). At $m_V=62$~GeV, $y=1.2$ and $\theta=90^\circ$, $g$ increases from 0.072 at $m_N=64$~GeV to 0.14 at 80~GeV, and the EDM from $2.1\times10^{-31}$ to $1.8\times10^{-30}\,e$~cm. The whole range is allowed at present and within the future reach. A dark lepton closer in mass to $V$ is more abundant before its decay (0.3\% of the DM at 64~GeV).

\begin{figure}[t]
\centering
\includegraphics[width=0.99\textwidth]{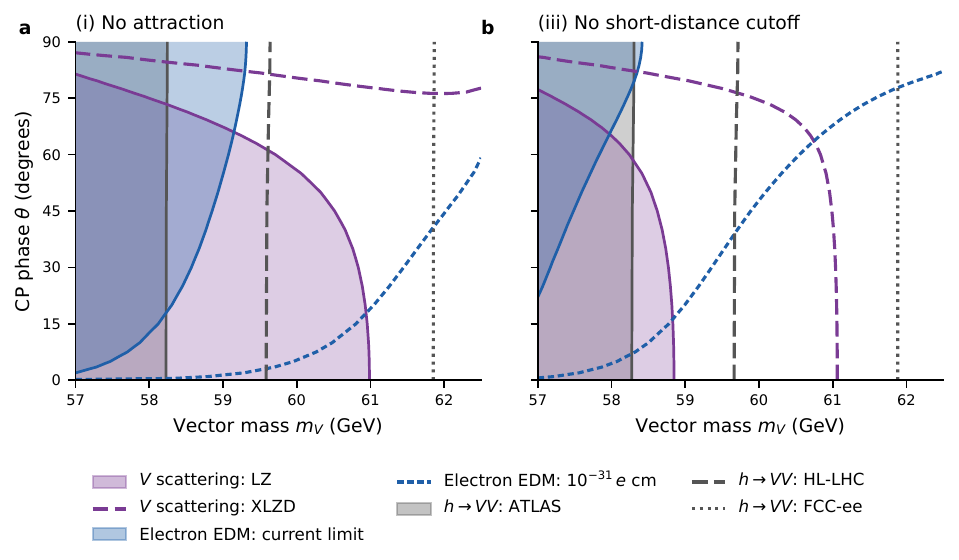}
\caption{Same as Fig.~\ref{fig:plane}(a), which uses our central choice, treatment (ii) of Section~\ref{sec:somm}, but without attraction between slow particles, treatment (i) (a), and with the potential of Eq.~\eqref{eq:pot2} at all distances, treatment (iii) (b).}
\label{fig:attr}
\end{figure}

\paragraph*{Treatment of the attraction.}
Figure~\ref{fig:attr} repeats Fig.~\ref{fig:plane}(a) for the treatments (i) and (iii) of Section~\ref{sec:somm}. The largest effect is on the CP-even coupling. At $\theta=0^\circ$ the lower limit on $m_V$ from the scattering of $V$ is 61.0~GeV in case~(i) and 58.8~GeV in case~(iii), compared with 59.9~GeV for our central choice~(ii). At $m_V=62$~GeV, $\sigma_V$ is 0.39, 0.12 and 0.03 times the LZ limit in cases (i), (ii) and (iii).
At $m_V=62$~GeV, $y=1.2$ and $\theta=90^\circ$ the EDM is $1.0\times10^{-30}$, $5.8\times10^{-31}$ and $3.7\times10^{-31}\,e$~cm in the three cases. For intermediate phases the EDM changes by up to an order of magnitude.

Without attraction, all of the remaining region is within the reach of XLZD or of the EDM measurement. In all three cases the pattern is the same: small phases are tested by the scattering of $V$, and large phases by the EDM. The position of the boundaries should be regarded as uncertain at the level of the difference between the panels.

%%%%%%%%%%%%%%%%%%%%%%%%%%%%%%
\section{Discussion and Summary}\label{sec:summary}

In this section we first discuss the open theoretical issues of the model, namely its completion at high scales and the size of the tree-level Higgs portal, and the signals at colliders, in particular the invisible decay $h\to VV$. We then summarize the paper.

\paragraph*{Completion at high scales.}
The instability of the electroweak vacuum (Section~\ref{sec:theory}) is the most important limitation of the model. The model has to be completed at the scale where it appears, for example by additional bosons coupled to $H$. We assume that the new physics respects the custodial symmetry SU(2)$_C$ and dark-lepton number, up to the small coupling $y_\ell$, so that it does not induce faster decays of $V$. The dark scalar sector also needs a completion at the TeV scale, because $\lambda_D$ becomes nonperturbative. Gravitational positivity bounds~\cite{Tokuda:2020mlf}, whose validity from the viewpoint of string theory is still under discussion, may give independent information on the scale of new physics, as studied for Higgs-portal scalar DM in Ref.~\cite{Yamashita:2025ghf}.

\paragraph*{Tree-level Higgs portal.}
The assumption $\lambda_{HD}=0$ is not protected by a symmetry. The dark leptons do not couple to $H_D$ directly, so that no contribution arises at one loop. At two loops a contribution proportional to $\alpha_D^2|y|^2$ is expected, which can exceed the size $|\lambda_{HD}|\sim10^{-3}$ above which $h$--$h_D$ mixing changes the direct detection of $V$. This is an order-of-magnitude estimate. A small $\lambda_{HD}$ thus requires some cancellation. A small tree-level portal coupling is also assumed in another model with a radiative Higgs portal~\cite{DiFranzo:2015nli}.

\paragraph*{Collider searches.}
The most promising signal at colliders is the invisible decay $h\to VV$. Its branching ratio is almost fixed by the relic abundance, and searches at the HL-LHC and the FCC-ee can test the model up to $m_V\simeq60$ and 62~GeV, respectively (Section~\ref{sec:brh}). The dark leptons themselves are more difficult to produce. For the points of Table~\ref{tab:bench}, the states $E^-$ and $N_2$ have masses above 5~TeV and are beyond the reach of the LHC.

\paragraph*{Summary.}
We have studied SU(2)$_D$ vector DM that couples to the SM through a Higgs portal generated by loops of dark leptons. The Yukawa couplings of the dark leptons to the SM Higgs doublet contain one CP phase, which determines the ratio of the CP-even and CP-odd operators $|H|^2V^a_{\mu\nu}V^{a\mu\nu}$ and $|H|^2V^a_{\mu\nu}\tilde V^{a\mu\nu}$.

Near the Higgs resonance the relic abundance can be explained for any value of the phase. It fixes the branching ratio of $h\to VV$, which excludes $m_V\lesssim58.2$~GeV at present. The remaining signals depend on the phase. In the CP-conserving limit the scattering of $V$ excludes masses below about 60~GeV. For large phases this signal disappears, and the model is tested by the electron EDM. For $\alpha_D=0.5$, $y=1.2$ and $m_N=70$~GeV, XLZD, an EDM measurement of $10^{-31}\,e$~cm and a Higgs factory together cover about 90\% of the allowed region in $m_V$ and $\theta$.

The same phase induces an EDM of the lightest dark lepton $N$ at one loop. If $N$ were stable, direct detection through photon exchange would restrict the phase to at most a few degrees from the CP-conserving values, although $N$ is less than 0.1\% of the DM. The gauge symmetry allows a coupling $y_\ell$ to the SM leptons through which $N$ decays into $V$ and a neutrino. Since the width of $N$ is proportional to $|y_\ell|^2$ and that of $V$ to $|y_\ell|^4$, $N$ can disappear before today even if we require the lifetime of $V$ to exceed $10^{29}$~s, as suggested by searches for decaying DM and far longer than the age of the Universe of about $4\times10^{17}$~s (Section~\ref{sec:decay}).

These statements rely on two assumptions, a very small breaking of dark-lepton number and a small tree-level Higgs portal, and they are limited by the treatment of the strong attraction between the vectors, which changes the EDM and the scattering rates by factors of a few to ten.
The most important directions for further work are a relativistic treatment of the interaction between the vectors and a completion of the model at several tens of TeV or below that stabilizes the electroweak vacuum.

\paragraph*{Acknowledgements}
{\sloppy This work is supported by JSPS KAKENHI Grant Number JP24K17040.\par}

\paragraph*{Use of AI tools}
This work started from the author's idea of SU(2)$_D$ gauge bosons $V^\pm$ as dark matter, which was developed into the present model through discussions with Claude (Anthropic), a generative AI tool.
Claude (Opus~5.6) also assisted with the literature survey, with the drafting of the manuscript, and with the calculations and the preparation of the figures, under the direction of the author.
The author takes full responsibility for the content of this paper.

\end{document}